\documentclass[aip,jcp,reprint,amsmath,amssymb]{revtex4-2}

\usepackage{graphicx}
\graphicspath{{figures/}}
\usepackage{dcolumn}
\usepackage{bm}
\usepackage{xcolor}

\newcommand{\ket}[1]{\left|#1\right>}

\newcommand{\braket}[2]{\left< #1\vphantom{#2}\right. \left|#2\vphantom{#1}\right>}
\newcommand{\sandwich}[3]{\left< #1\vphantom{#2}\vphantom{#3}\right|\left. #2 \vphantom{#1}\vphantom{#3} \right. \left| #3 \vphantom{#1}\vphantom{#2}\right>}
\newcommand{\opr}[1]{{\hat{#1}}}
\newcommand{\ninej}[9]{\begin{Bmatrix}#1&#2&#3\\#4&#5&#6\\#7&#8&#9\end{Bmatrix}}
\newcommand{\muEh}{\ensuremath{\,\mu E_\mathrm{h}}}
\newcommand{\mEh}{\ensuremath{\,\mathrm{m}E_\mathrm{h}}}
\newcommand{\bxr}[2]{B$_{#1}$-XR[$#2$]}

\begin{document}

\title{Excitonic renormalization for strongly overlapping fragments: an exact bridge for the leading orbital pairs}

\author{Marco Bauer}
\email[]{mmbau@kth.se}
\affiliation{Division of Theoretical Chemistry and Biology, KTH Royal Institute of Technology, SE-100 44 Stockholm, Sweden}

\date{\today}

\begin{abstract}
\noindent
Excitonic renormalization (XR) couples correlated states of isolated fragments through an expansion in the
inter-fragment orbital overlap. Its convergence is governed by the singular values of the inter-fragment overlap, and
it breaks down when a few corresponding orbital pairs approach complete overlap, as at covalent bonds and other close
contacts. In the corresponding-orbital basis, the overlap operator factorizes exactly into a part for these
strong pairs, summed to all orders on their small Fock space, and the ordinary XR series in the remaining
weak pairs. The fragment states are split exactly by the occupation of their strong orbitals, so that the matrix elements
factorize into precomputed tables for the strongly overlapping orbitals and transition densities from the spin-adapted XR machinery for the weak ones. The method is
exact in the strongly overlapping orbital pairs and, just like plain XR, systematically improvable in the others.
With one exact pair, it reproduces FCI to a few $\mu E_\mathrm{h}$ along a
dinitrogen reduction path at a borylene and for an iron photosensitizer in strictly fragment-local orbitals, for which
the plain overlap series does not converge, and it gives the exchange coupling of a copper(II)--nitroxide system accurate to within a wavenumber already at zeroth order, where the plain series needs second order.
\end{abstract}

\maketitle

\section{\label{sec:intro}Introduction}

Many interactions between molecular units are weak in almost every respect except for a few orbital pairs at the
contact. A ligand that coordinates to a metal through one donor orbital,\cite{Berben.2024} a hydrogen or halogen bond
formed by one lone pair and one $\sigma^*$ orbital,\cite{Cavallo.2016} the frontier orbitals of donor--acceptor
complexes\cite{Rosokha.2008} and of stacked $\pi$ radicals,\cite{Kertesz.2019} and the close contact of nominally weakly
bound species such as the beryllium dimer\cite{Merritt.2009} all share this structure: the strong interaction is confined
to a small, well-defined set of orbital pairs, while the rest of the units is perturbed only weakly.

Fragment methods in orthonormal localized orbitals, such as active-space decomposition (ASD),\cite{Parker.2013} the
localized active space methods (LASSCF/LASSI)\cite{Hermes.2019, Pandharkar.2022} or tensor-product selected CI
(TPSCI),\cite{Abraham.2020} absorb such strong interactions into the orbitals. The standard machinery of orthonormal CI
then applies and strong overlap poses no numerical problem, but the fragment states acquire orthogonalization tails,
depend on the supersystem, lose the identity of the isolated fragments, and represent the overlap physics, i.e.\ the
Pauli repulsion and the overlap contributions to exchange and charge transfer, only implicitly. Absolutely localized
orbitals\cite{Stoll.1980, Khaliullin.2006} keep the states of the isolated fragments. This keeps the fragment
calculations small in runtime and memory, makes the fragment states transferable between geometries, environments and
partners, and expresses the supersystem wave function in the units of chemical intuition, so that it can be interpreted
directly. The price is an explicit treatment of the overlap, which is hardest where a few pairs overlap strongly.

Retaining the overlap physics explicitly within a multireference description distinguishes excitonic renormalization
(XR).\cite{Dutoi.2019, Liu.2019} LASSI-type methods and ASD do not include it at all, and nonorthogonal CI\cite{Thom.2009, Sundstrom.2014} includes it
exactly, but by brute force for all pairs of determinants, which restricts it to compact fragment
wave functions. XR contracts fragment transition densities with biorthogonalized integrals and expands the overlap
operator in powers of the deviation of the orbital overlap matrix from the identity, giving the series
XR[$n$].\cite{Bauer.2024} For the beryllium dimer, XR[2] agrees with FCI up the repulsive wall but deviates at shorter
distances.\cite{Bauer.2024, Bauer.2025} With the implementation of the companion paper,\cite{PaperA} this becomes a
breakdown in larger basis sets: in cc-pVDZ, the truncated product-state overlap $\mathbf{S}^{[2]}$ is indefinite below
about 3.4\,\AA, while the minimum lies near 2.45\,\AA. Higher orders do not help, since the series does not converge
where the overlap of an orbital pair approaches one, which is precisely the situation at the contacts described above.

The convergence of the series depends only on the singular values of the inter-fragment orbital overlap.
In the corresponding-orbital basis,\cite{Amos.1961} the overlap operator factorizes exactly into one finite polynomial
per orbital pair, so that a few strong pairs can be summed to all orders on their Fock space, called the
\textit{bridge} here, while the weak pairs keep the converging XR series. The fragment states and their transition densities
remain those of the isolated fragments, since the bridge only reorganizes how they are contracted. Assigning the strong
directions to a fragment of their own or to one of the fragments, in contrast, removes directions that the isolated
fragments need, and a canonical orthogonalization of the product basis removes the dominant product states.

\section{\label{sec:theory}Theory}

\subsection{\label{sec:recap}Excitonic renormalization and the overlap series}

Consider two fragments $A$ and $B$, with correlated states $\ket{\psi_{i_A}}$ and $\ket{\psi_{i_B}}$ in absolutely
localized orbitals, several charge and spin sectors per fragment, and the antisymmetrized product basis
$\ket{\Psi_I} = \ket{\psi_{i_A}\psi_{i_B}}$.\cite{Dutoi.2019, Bauer.2024} The XR Hamiltonian in the model product
space is $\bar{\mathbf{S}}\tilde{\mathbf{H}}$, with the overlap matrix $\mathbf{S}$ of the model product states and the
matrix $\tilde{\mathbf{H}}$ of the Hamiltonian between them, both evaluated through the overlap operator $\opr{S}$,
\begin{equation}
\label{eq:SH}
    \tilde{H}_{IJ} = \sandwich{\Psi^{I}}{\opr{S}\opr{\mathcal{H}}}{\Psi_{J}} , \qquad
    S_{IJ} = \sandwich{\Psi^{I}}{\opr{S}}{\Psi_{J}} ,
\end{equation}
where the bra is built from the biorthogonal complement space and the Hamiltonian contains the biorthogonalized
integrals $h^p_q = \sandwich{\chi^p}{\opr{h}}{\chi_q}$ and $v^{pq}_{rs} = \frac14\sandwich{\chi^p\chi^q}{\opr{v}}{\chi_r\chi_s}$.

The overlap operator is expanded in powers of $\boldsymbol{\sigma} = \mathbf{s} - \mathbf{1}$ as in the companion paper,\cite{Bauer.2024, PaperA}
\begin{equation}
\label{eq:Spractical}
    \opr{S} = 1 + \sum_{pq}\sigma_{pq}\,\opr{c}_p\opr{a}^q
    + \frac{1}{2}\sum_{pqrs}\sigma_{pq}\sigma_{rs}\,\opr{c}_p\opr{c}_r\opr{a}^s\opr{a}^q + \cdots ,
\end{equation}
where $\opr{c}_p$ and $\opr{a}^p$ are the creation and annihilation operators of the biorthogonal bases
$\{\ket{\chi_p}\}$ and $\{\ket{\chi^p}\}$, respectively, and obey the anticommutation relation $\{\opr{a}^p, \opr{c}_q\} = \delta^p_q$. Within one fragment, whose orbitals are
orthonormal, they act like ordinary creation and annihilation operators, and fragment-local quantities such as the
transition densities and the splitting of the fragment states below are written with $\opr{a}^\dagger_p$ and
$\opr{a}_p$, as in Refs.~\onlinecite{Bauer.2024, PaperA}.
XR[$n$] truncates $\opr{S}$ after the $n$th power of $\boldsymbol{\sigma}$ in both
matrices.\cite{Bauer.2024} The spin-adapted evaluation of the diagrams of this expansion from reduced fragment densities
is described in the companion paper.\cite{PaperA}
The $k$th term of Eq.~\eqref{eq:Spractical}
contains $k$ factors of $\boldsymbol{\sigma}$ and equals $\frac{1}{k!}{:}\opr{X}^k{:}$ with the one-body operator
$\opr{X} = \sum_{pq}\sigma_{pq}\,\opr{c}_p\opr{a}^q$, where ${:}\cdots{:}$ denotes the normal-ordering of the field operator string. The series is therefore a normal-ordered exponential,
\begin{equation}
\label{eq:Sexp}
    \opr{S} = {:}e^{\opr{X}}{:} = \sum_{k\ge0}\frac{1}{k!}{:}\opr{X}^k{:} .
\end{equation}
The normal ordering ensures that every electron is transferred at most once, so ${:}\opr{X}^k{:}$ moves $k$ different
electrons, each with one factor of $\boldsymbol{\sigma}$, whereas in the ordinary exponential the transfers would
compound.
All approximations of XR and of the bridge act on
$\opr{S}$ only, because the biorthogonalized integrals already contain the full inverse overlap.

\subsection{\label{sec:convergence}Corresponding orbitals and the convergence of the series}

Every rotation of the orbitals within a fragment leaves all XR results unchanged.
One may therefore
choose, in each fragment, the corresponding orbitals\cite{Amos.1961} defined by the singular value decomposition of the
inter-fragment block of the overlap of the active orbitals, $\mathbf{s}_{AB} = \mathbf{U}\,\mathrm{diag}(\sigma_i)\,\mathbf{V}^T$.
In this basis
\begin{equation}
\label{eq:corresponding}
    \braket{\chi_{A_i}}{\chi_{A_j}} = \braket{\chi_{B_i}}{\chi_{B_j}} = \delta_{ij} , \quad \braket{\chi_{A_i}}{\chi_{B_j}} = \sigma_i\,\delta_{ij} ,
\end{equation}
creating a basis of independent pairs.

The operator $\opr{X}$ of Eq.~\eqref{eq:Sexp} then decomposes into commuting contributions of the individual pairs and
spins,
\begin{align}
    \opr{X} &= \sum_i\sum_\tau \opr{X}_{i\tau} , \nonumber\\
    \opr{X}_{i\tau} &= \sigma_i\big(\opr{c}_{A_i\tau}\opr{a}^{B_i\tau} + \opr{c}_{B_i\tau}\opr{a}^{A_i\tau}\big) ,
\end{align}
which act on disjoint modes, so that the normal-ordered exponential factorizes, ${:}e^{\opr{X}}{:} = \prod_{i\tau}\opr{f}_{i\tau}$.
Normal ordering the square gives ${:}\opr{X}_{i\tau}^2{:} = -2\sigma_i^2\,\opr{n}_{A_i\tau}\opr{n}_{B_i\tau}$ with $\opr{n}_{p\tau} = \opr{c}_{p\tau}\opr{a}^{p\tau}$, since the
two terms that transfer twice in the same direction vanish by the Pauli principle, and ${:}\opr{X}_{i\tau}^3{:} = 0$,
since three creators cannot be placed on two spin orbitals. Each factor therefore terminates at second order, yielding
\begin{align}
\label{eq:f}
    \opr{f}_{i\tau} &= {:}e^{\opr{X}_{i\tau}}{:} \nonumber\\
    &= 1 + \sigma_i\big(\opr{c}_{A_i\tau}\opr{a}^{B_i\tau} + \opr{c}_{B_i\tau}\opr{a}^{A_i\tau}\big)
      - \sigma_i^2\,\opr{n}_{A_i\tau}\opr{n}_{B_i\tau} .
\end{align}
In the basis $\ket{0}$, $\opr{c}_{A}\ket{0}$, $\opr{c}_{B}\ket{0}$, $\opr{c}_{A}\opr{c}_{B}\ket{0}$, the singly occupied states are coupled by the overlap and the doubly occupied state is scaled by $1-\sigma_i^2$, i.e.\ $\opr{f}_{i\tau} = 1 \oplus \left(\begin{smallmatrix}1&\sigma_i\\\sigma_i&1\end{smallmatrix}\right)
\oplus (1-\sigma_i^2)$.

First, this shows that the exact factor becomes singular for $\sigma_i \to 1$, and since its highest-order term is then large, the truncated series yields significant errors.
Taking the Be dimer with a frozen core, for example, the largest overlap at 3.0\,\AA\ is $\sigma_1 = 0.878$, $0.957$ and $0.988$ in the
6-31G, cc-pVDZ and cc-pVTZ basis sets, respectively, and the lowest eigenvalue of $\mathbf{S}^{[2]}$ in cc-pVDZ is $-0.68$,
against an exact $+0.021$.

A second consequence is that each pair contributes up to fourth order in $\sigma_i$, depending on the number of electrons in the pair.
If both orbitals of a pair are doubly occupied, each contributes with a factor of $1-\sigma_i^2$, giving $(1-\sigma_i^2)^2 = 1 - 2\sigma_i^2 + \sigma_i^4$ for the pair.
Hence, truncating at second order yields $1 - 2\sigma_i^2$, which is negative for $\sigma_i > 1/\sqrt{2}$, so e.g.\ for
$\sigma_i = 0.9$ it gives $-0.62$ instead of the exact $0.036$, which is in line with the numbers of the Be dimer example from above and shows why the truncated series becomes indefinite. This also explains why the improvements in overlap, and therefore also in energy, are typically large for even orders and small for odd orders, and it shows why higher XR orders oscillate strongly at large overlaps, while XR[0] remains smooth.

Typically, only a few orbital pairs overlap strongly, but, as can be seen from the above analysis, they have a massive impact on the accuracy of the method, because the series converges slowly. These pairs can neither be dropped, nor reassigned to either one or a new fragment, since these introduce significant errors and non-physical fragments, so the only remedy is to sum the strong pairs to all orders.

\subsection{\label{sec:factorization}Factorization of the overlap operator}

Let $\mathcal{S}$ be the set of the $K$ strong pairs and $\mathcal{W}$ that of the weak ones. The orbitals split into
$A = A_w \oplus A_s$ and $B = B_w \oplus B_s$, and the bridge $\mathcal{B} = A_s \oplus B_s$ is exactly orthogonal to
$A_w$ and $B_w$. With Eq.~\eqref{eq:f},
\begin{equation}
\label{eq:TBSw}
    \opr{S} = \opr{T}_\mathcal{B}\,\opr{S}_w , \qquad
    \opr{T}_\mathcal{B} = \prod_{i\in\mathcal{S}}\prod_\tau \opr{f}_{i\tau} ,
\end{equation}
where
\begin{equation}
\label{eq:Sw}
    \opr{S}_w = {:}e^{\opr{X}_w}{:} = \sum_k \frac{1}{k!}{:}\opr{X}_w^k{:} , \qquad
    \opr{X}_w = \sum_{i\in\mathcal{W}}\sum_\tau\opr{X}_{i\tau} ,
\end{equation}
with $[\opr{T}_\mathcal{B}, \opr{S}_w] = 0$. The bridge factor $\opr{T}_\mathcal{B}$ is exact, a spin scalar,
conserves the numbers of $\alpha$ and $\beta$ electrons in the bridge, and acts on its $4^{2K}$-dimensional Fock space (16
determinants for $K=1$). The weak factor $\opr{S}_w$ is the overlap series of XR with the strong pairs removed.
The weak order $m$ counts the powers of the weak $\sigma_i$, while the strong pairs are kept to all orders, so
\begin{align}
\label{eq:Sm_Hm}
    \mathbf{S}^{(m)}_{IJ} &= \sandwich{\Psi^I}{\opr{T}_\mathcal{B}\,\opr{S}^{(m)}_w}{\Psi_J} , \nonumber\\
    \tilde{\mathbf{H}}^{(m)}_{IJ} &= \sandwich{\Psi^I}{\opr{T}_\mathcal{B}\,\opr{S}^{(m)}_w\,\opr{\mathcal{H}}}{\Psi_J} ,
\end{align}
and the energy at weak order $n$ is still given by the expression
\begin{equation}
\label{eq:En}
    E^{(n)} = \min\,\mathrm{eig}\Big[\Big(\sum_{m\le n}\mathbf{S}^{(m)}\Big)^{-1}\sum_{m\le n}\tilde{\mathbf{H}}^{(m)}\Big] .
\end{equation}
This method is denoted by \bxr{K}{n}. For $K = 0$ it is XR[$n$], while for $K$ equal to the number of all pairs, or for $n$ large
enough to exhaust the weak pairs, it is the exact energy $E_P$ of the model product space, i.e.\ the energy obtained with
the exact overlap of the chosen fragment states.

Evaluating the working equations, often referred to as diagrams, requires bringing the operator strings into normal order. This is already done for $\mathbf{S}$, since $\opr{T}_\mathcal{B}$ acts on a different Fock space than the weak part and includes all contractions. The same reasoning applies for $\opr{T}_\mathcal{B}$ in the Hamiltonian term, but additional lower-rank correction terms enter through $\opr{S}^{[k]}\opr{\mathcal{H}}$.
Normal ordering by Wick's theorem for one overlap factor and the one-electron operator gives
\begin{multline}
\label{eq:contraction}
    \sum_{pqrs}\sigma_{pq}h^r_s\,\opr{c}_p\opr{a}^q\,\opr{c}_r\opr{a}^s
    = \sum_{pqrs}\sigma_{pq}h^r_s\,{:}\opr{c}_p\opr{a}^q\opr{c}_r\opr{a}^s{:} \\
    + \sum_{ps}(\boldsymbol{\sigma}\mathbf{h})^p_s\,\opr{c}_p\opr{a}^s .
\end{multline}
In the contracted term the overlap factor is absorbed into the integral, leading to symmetric or singly biorthogonalized integrals, which can then all be absorbed into a term with the same field operator string.\cite{Bauer.2024}
However, if only the weak part $\boldsymbol{\sigma}_w$ of $\boldsymbol{\sigma}$ is contracted with the integrals as $(\mathbf{1}+\boldsymbol{\sigma}_w)\mathbf{h}$, they do not transform into symmetric integrals anymore.
In general, with $D_m[\opr{\mathcal{H}}] = \frac{1}{m!}\langle{:}\opr{X}_w^m\,\opr{\mathcal{H}}{:}\rangle$ the diagram with $m$ overlap factors as
operators, the order-$m$ part of $\opr{S}\opr{\mathcal{H}}$ is
\begin{multline}
\label{eq:delta}
    \langle\opr{S}_w^{(m)}\opr{\mathcal{H}}\rangle = D_m[\opr{\mathcal{H}}] \\
    + D_{m-1}[\opr{\mathcal{H}}[\delta_1]] + D_{m-2}[\opr{\mathcal{H}}[\delta_2]] ,
\end{multline}
where $\opr{\mathcal{H}}[\delta_n]$ has $\boldsymbol{\sigma}_w$ applied to $n$
creation indices. Such a term is called a $\delta$ move below.

\subsection{\label{sec:split}Splitting the fragment states}

Every fragment state is exactly
\begin{equation}
\label{eq:split}
    \ket{\psi_{i_A}} = \sum_\mu \opr{\mu}^\dagger\,\ket{\psi_{i_A\mu}} , \qquad
    \ket{\psi_{i_A\mu}} = \opr{\mu}\,\opr{P}_\mu\ket{\psi_{i_A}} ,
\end{equation}
where $\mu$ runs over the $4^K$ occupation strings of the strong orbitals $A_s$, $\opr{\mu}^\dagger$ creates them,
$\opr{P}_\mu$ projects onto that occupation, i.e.\ only the CFGs whose strong occupation equals $\mu$ are kept, and the \textit{weak parts} $\ket{\psi_{i_A\mu}}$ live in the Fock space of $A_w$.
Annihilating electrons in the weak parts lets them reach charges that the fragment states themselves do not have, e.g.\ removing both strong electrons from a
cation gives each fragment a weak part of charge $+2$. The weak parts of all states of a weak sector are neither normalized nor
orthogonal.
Applying a singular value decomposition and truncating at a threshold gives the orthonormal basis $\{\ket{W_\kappa}\}$ of their span, in which the weak parts are expanded,
$\ket{\psi_{i_A\mu}} = \sum_\kappa X_{\kappa,\,i_A\mu}\ket{W_\kappa}$.
Their transition densities are then
$\mathbf{X}^T_\mathrm{bra}\boldsymbol{\rho}_W\mathbf{X}_\mathrm{ket}$, with $\boldsymbol{\rho}_W$ the densities between the
basis vectors and $\mathbf{X}$ their expansion coefficients.

With that
the product state becomes
\begin{equation}
\label{eq:prod}
    \ket{\Psi_I} = \sum_{\mu\nu}\epsilon_{\mu\nu}\;\opr{\mu}^\dagger_A\opr{\nu}^\dagger_B\;\ket{\psi_{i_A\mu}\psi_{i_B\nu}} ,
\end{equation}
with $\epsilon_{\mu\nu} = (-1)^{N(\psi_{i_A\mu})\,n(\nu)}$,
where $N(\psi_{i_A\mu})$ is the number of electrons of a weak part and $n(\nu)$ that of a bridge string, correcting for the swap between $\opr{\nu}^\dagger_B$ and the creators for $\ket{\psi_{i_A\mu}}$. For an operator $\opr{O} = \varepsilon_O\,\opr{O}_\mathcal{B}\opr{O}_A\opr{O}_B$
acting on orbitals of the bridge, weak-$A$ and weak-$B$ blocks with the
permutation sign $\varepsilon_O$ as well as parities $p_A$,
$p_B$ and $p_w = p_A + p_B$, the matrix element factorizes,
\begin{multline}
\label{eq:factorized}
    \sandwich{b\,w_Aw_B}{\opr{T}_\mathcal{B}\opr{O}}{b'\,w'_Aw'_B}
    = \varepsilon_O\,(-1)^{p_w n(b')+p_B N(w'_A)} \\
    \times \sandwich{b}{\opr{T}_\mathcal{B}\opr{O}_\mathcal{B}}{b'}\,
    \sandwich{w_A}{\opr{O}_A}{w'_A}\,\sandwich{w_B}{\opr{O}_B}{w'_B} ,
\end{multline}
into a \textit{bridge table} and two weak transition densities. The bridge tables are matrices of the dimension of the
bridge Fock space and are computed once. For $K = 1$ they follow directly from Eq.~\eqref{eq:f}, e.g.\
$\sandwich{A_\alpha B_\alpha}{\opr{T}_\mathcal{B}}{A_\alpha B_\alpha} = 1-\sigma^2$,
$\sandwich{A_\alpha A_\beta}{\opr{T}_\mathcal{B}}{B_\alpha B_\beta} = \sigma^2$ and
$\sandwich{A_\alpha B_\beta}{\opr{T}_\mathcal{B}}{A_\alpha A_\beta} = \sigma$.

\subsection{\label{sec:hamiltonian}Partition of the Hamiltonian}

Every index of $\opr{\mathcal{H}}$ lies on the bridge or on one of the weak fragments. The bridge and the weak orbitals
interact like any two parts of a system, already at XR[0] and in the same way as the active and inactive orbitals of an
active-space decomposition, so that the integrals are not block diagonal in these classes, and
\begin{equation}
    \opr{\mathcal{H}} = \opr{H}_\mathrm{weak} + \opr{H}_\mathrm{strong} + \opr{H}_\mathrm{mixed}
\end{equation}
collects the terms with only weak, only strong, and both types of field operators. With Eqs.~\eqref{eq:delta} and \eqref{eq:factorized},
the order-$m$ contributions are
\begin{align}
    \tilde{\mathbf{H}}^{(m)}_\mathrm{weak} ={}& \langle\opr{T}_\mathcal{B}\rangle\otimes\Big(D_m[\opr{H}_\mathrm{weak}]
       + D_{m-1}[\opr{H}_\mathrm{weak}[\delta_1]] \nonumber\\
       &+ D_{m-2}[\opr{H}_\mathrm{weak}[\delta_2]]\Big) , \\
    \tilde{\mathbf{H}}^{(m)}_\mathrm{strong} ={}& \langle\opr{T}_\mathcal{B}\,\opr{H}_\mathrm{strong}\rangle
       \otimes\langle\opr{S}^{(m)}_w\rangle , \\
    \tilde{\mathbf{H}}^{(m)}_\mathrm{mixed} ={}& \sum_{\text{topologies}}\frac{w_H}{k!}\,
       \langle\opr{T}_\mathcal{B}\,{:}\opr{X}_w^k\,\opr{H}_\mathrm{mixed}[\delta_n]{:}\rangle ,
\end{align}
with $k + n = m$,
where $\otimes$ denotes the factorized evaluation of Eq.~\eqref{eq:factorized} and $w_H$ is 1 for one-electron and
$\frac12$ for two-electron terms. The weak terms are XR diagrams between the weak parts, which now include
three-electron transfers
at second order, for instance, that plain XR[2] does not require, because the weak
parts span a wider range of charges. The strong terms are bridge tables of $\opr{T}_\mathcal{B}$ times the bridge
Hamiltonian, multiplied by the weak overlap. A mixed topology is specified by the integral, the class of each of its field operators
(at least one strong and one weak), the subset of weak creators that are $\delta$-moved to the other fragment, and the $k$
overlap factors with their directions.
Each mixed term is a product of a
bridge table with additional strong-orbital indices and weak densities, as in Eq.~\eqref{eq:factorized}. Representative examples are given
in Appendix~\ref{app:mixed}.

\subsection{\label{sec:spin}Spin adaptation}

The fragment states are spin eigenfunctions expanded in genealogical CSFs.\cite{Pauncz.1979, PaperA} If the strong
orbitals are placed last in the orbital ordering of the genealogical coupling, the weak remainder of every CSF has a
definite spin. Since the genealogical coupling builds a CSF recursively, orbital by orbital, such a CSF is a CSF of the
weak orbitals coupled to the strong electrons. The projector $\opr{P}_\mu$ of Eq.~\eqref{eq:split} therefore keeps
whole CSFs, and removing the strong electrons maps every kept CSF onto a single CSF of the weak orbitals, up to a
Clebsch--Gordan factor, so that the splitting is spin adapted without any recoupling of the weak parts. For $K = 1$, with
the strong orbital $s$ and the strings $\mu = s^0$, $s_\alpha$, $s_\beta$ and $s^2$, one obtains
\begin{multline}
\label{eq:split_spin}
    \ket{\psi; SS} = \ket{\psi_{s^0}} + \opr{a}^\dagger_{s\alpha}\opr{a}^\dagger_{s\beta}\ket{\psi_{s^2}} \\
    + \sum_{S_w = S\mp\frac12}\sum_\tau\braket{S_w, S-\tau;\tfrac12 \tau}{SS}\,\opr{a}^\dagger_{s\tau}\ket{\psi_{s^1}[S_w]_{S-\tau}} ,
\end{multline}
where the weak parts $\psi_{s^0}$, $\psi_{s^1}[S_w]$ and $\psi_{s^2}$, labeled by the occupation of $s$ as by $\mu$ in
Eq.~\eqref{eq:split}, have $N$, $N-1$ and $N-2$ electrons and spins $S$, $S_w$ and $S$, respectively,
$\tau$ is the spin projection of the strong spin orbital,
and the weak parts are read off the single- and pair-annihilator densities of the fragment states with respect to the strong orbital. For
$K > 1$ the splitting is applied recursively, which naturally fits the recursive genealogical coupling algorithm, and the sequentially coupled result is recoupled numerically to a weak part
times one coupled strong configuration, $[\psi_{i_A\mu}\,\mu]^{S_{i_A}}$, where $\mu$ now labels the occupations and
intermediate spins of the strong orbitals, $s_\mu$ is their total spin and $S_{i_A\mu}$ that of the weak part.

The bridge and weak operators are spin scalars on their own, so each component of the product state, coupled as
$[[\psi_{i_A\mu}\,\mu]^{S_{i_A}}[\psi_{i_B\nu}\,\nu]^{S_{i_B}}]^S$, has to be recoupled to
$[[\psi_{i_A\mu}\psi_{i_B\nu}]^{S_w}[\mu\nu]^{S_s}]^S$, which gives the $9j$ coefficient
\begin{multline}
\label{eq:9j}
    c^{S_wS_s}_{i_A\mu,\,i_B\nu} = (-1)^{N(\psi_{i_A\mu})\,n(\nu)}\sqrt{g_{S_{i_A}}g_{S_{i_B}}g_{S_w}g_{S_s}} \\
    \times\ninej{S_{i_A\mu}}{s_\mu}{S_{i_A}}{S_{i_B\nu}}{s_\nu}{S_{i_B}}{S_w}{S_s}{S} ,
\end{multline}
where $g_x = 2x+1$ denotes the multiplicity of $x$, as in the companion paper.\cite{PaperA}
Since $\opr{T}_\mathcal{B}$ and $\opr{S}^{(k)}_w$ act on the bridge and on the weak orbitals separately, the matrix
elements in the recoupled basis are diagonal in $S_s$ and $S_w$ and factorize, and the overlap of the product states
$I = (i_A, i_B)$ and $J = (j_A, j_B)$ becomes
\begin{multline}
\label{eq:S_spin}
    \mathbf{S}^{(k)}_{IJ} = \sum_{\mu\nu}\sum_{\mu'\nu'}\sum_{S_wS_s}
    c^{S_wS_s}_{i_A\mu,\,i_B\nu}\,c^{S_wS_s}_{j_A\mu',\,j_B\nu'} \\
    \times\sandwich{[\mu\nu]^{S_s}}{\opr{T}_\mathcal{B}}{[\mu'\nu']^{S_s}} \\
    \times\sandwich{[\psi_{i_A\mu}\psi_{i_B\nu}]^{S_w}}{\opr{S}^{(k)}_w}{[\psi_{j_A\mu'}\psi_{j_B\nu'}]^{S_w}} ,
\end{multline}
where $S_w$ and $S_s$ couple to $S$ (for a singlet, $S_w = S_s$), the first factor is the spin-adapted bridge table
$t_\mathcal{B}[\gamma,\gamma']$ between the bridge channels $\gamma = (\mu\nu, S_wS_s)$ and $\gamma' = (\mu'\nu', S_wS_s)$
(zero between channels of different $S_w$ or $S_s$), and the second a spin-adapted weak-dimer matrix element of the companion paper.\cite{PaperA} The weak Hamiltonian terms
follow with $\opr{S}^{(k)}_w$ replaced by the weak XR diagrams, and the strong ones with $\opr{T}_\mathcal{B}$
replaced by $\opr{T}_\mathcal{B}\opr{H}_\mathrm{strong}$.
The weak density elements follow from the reduced densities via the
Wigner--Eckart theorem in the stretched convention $M = S$.

\subsection{\label{sec:projected}Projected assembly}

The weak-dimer matrices enter only through their projections onto the product states. With
$\mathbf{S}^{(k)}_w$ in the coupled weak basis $[W_{\kappa_A}W_{\kappa_B}]^{S_w}$, Eq.~\eqref{eq:S_spin} becomes
\begin{equation}
    \mathbf{S}^{(k)}_{IJ} = \sum_{\gamma\gamma'}t_\mathcal{B}[\gamma,\gamma']\,\big(\mathbf{X}^{\gamma T}\mathbf{S}^{(k)}_w\mathbf{X}^{\gamma'}\big)_{IJ} ,
\end{equation}
with the projection matrices
\begin{equation}
    X^\gamma_{\kappa_A\kappa_B,\,I} = c^{S_wS_s}_{i_A\mu,\,i_B\nu}\,X_{\kappa_A,\,i_A\mu}\,X_{\kappa_B,\,i_B\nu} ,
\end{equation}
i.e.\ the expansion coefficients of the weak parts of both fragments weighted with the recoupling coefficient of the
channel. Every column of $\mathbf{X}^\gamma$ lives in a single weak sector pair. Each sector block of a weak term is therefore
projected as soon as it is evaluated, and the weak-dimer matrices, whose dimension is the sum over sector pairs of the
products of the weak-basis sizes, are never formed.
The memory per weak spin group is that of the caches, the largest sector
block and the sparse projection.

\subsection{\label{sec:choiceK}Choice of the strong pairs}

The number of strong pairs is chosen from the singular values of the active-space overlap, i.e.\ from the same quantity
that diagnoses the convergence of the series. All pairs with $\sigma_i$ above a threshold are treated exactly.
The weak order is
the XR order of the remaining series and both parameters are systematically improvable. A larger $K$ or a higher weak order
converges toward $E_P$, as shown in Sec.~\ref{sec:res_oracle}.

\section{\label{sec:implementation}Implementation}

The bridge is implemented in the same in-house code as the spin-adapted XR of the companion paper,\cite{PaperA}
with the fragment CI, the spin-adapted densities and the contraction kernels in \textsc{hummr}\cite{Ugandi.2023b} and the
integrals from \textsc{hummr}'s integral backend \textsc{lible}, for up to three strong pairs and any total spin.

Selected CI spaces are not closed under orbital rotations, so the corresponding orbitals are computed from the SCF
orbitals of the fragments before the selection. The selection, the CI and the state optimization then all run in the
rotated orbitals.

In practice, the projection of Eq.~\eqref{eq:split} is carried out configuration by configuration. For every CFG of a state whose strong occupation equals $\mu$, the electrons in the strong orbitals are removed, the remaining CFG of the weak orbitals is located in the CI space of the sector with correspondingly fewer electrons, and the coefficients of its CSFs are copied, up to a sign and, for singly occupied strong orbitals, a Clebsch--Gordan factor (Sec.~\ref{sec:spin}). With selected CI spaces, these weak CFGs are in general not part of the selected space of that sector, which was chosen for its own states. After the state optimization, every weak sector therefore gets a CI space of its own, which adds all weak CFGs reached in this way from the CFGs with a non-negligible weight in the optimized states. The weight dropped by this threshold is monitored through the norm sum rule $\sum_\mu\lVert\psi_{i_A\mu}\rVert^2 = 1$. The weak parts of each weak sector are then compressed into the weak basis $\{\ket{W_\kappa}\}$ by an SVD that discards small singular values.

Since the spin, $M$ and bridge algebra only produces scalar coefficients of the density paths, the integrals and overlap
weights of all mixed-term topologies with the same kinds of weak operators are summed into effective tensors, which are
contracted once per pair of density paths.

As for plain XR, the large densities are never formed, but instead their Hamiltonian
slots are contracted with the integrals inside the CI engine, and their overlap slots are restricted to the coupling
pairs. Every sector block of the weak overlap and Hamiltonian matrices is projected onto the product states as soon as
it is evaluated (Sec.~\ref{sec:projected}), so that no matrix of the dimension of the weak basis squared is stored.

\section{\label{sec:results}Results and Discussion}

\subsection{\label{sec:comp_details}Computational details}

All applications follow the protocol of the companion paper,\cite{PaperA} except for the rotation into corresponding orbitals before the selection (Sec.~\ref{sec:implementation}).
The overlap screen evaluates the lowest eigenvalue $\lambda_\mathrm{min}$ of the truncated
product-state overlap $\mathbf{S}^{[n]}$, $n = 1, 2, 3$, for $K = 0$, and, where needed, the corresponding weak series
for $K = 1$. As there, the integrals are computed with the RI-JK approximation in the def2-universal-JKFIT auxiliary
basis\cite{Weigend.2008} for the SCF, the CASCI and XR alike, and the fragment states are initialized the same way as in the companion paper. The density filter was tightened to $10^{-10}$ and up to 100 states were allowed per sector to reach \muEh\ accuracy.

The bridge adds new thresholds as well.
The closure of the weak parts adds the strong-empty configurations
reached from all configurations with a weight above $10^{-8}$ in the optimized states and the weak basis of each weak
sector keeps the singular vectors with singular values above $10^{-4}$ times the largest one.
All SCF, CASSCF, SC-NEVPT2, CASCI and selected CI (HCI) calculations, including the fragment CI of XR, are performed
with \textsc{hummr},\cite{Ugandi.2023b} and the DMRG calculations with the spin-adapted (SU(2)) DMRG\cite{Sharma.2012} of
\textsc{block2}.\cite{Zhai.2023} All computations were run on a single node with at most 64 threads and 128\,GB of RAM (AMD
EPYC Milan, Zen~3).

\subsection{\label{sec:res_oracle}Validation against a brute-force product-space reference}

For Be$_2$ with the 1s frozen in 6-31G and cc-pVDZ, the exact overlap and Hamiltonian matrices of the
product space of the chosen fragment states are computed by brute force.
The $K$ strong corresponding-orbital pairs keep their overlaps, while the overlaps $\sigma_k$ of
all weak pairs ($k > K$) are multiplied by a parameter $t$, with the integrals kept fixed. With $t = 1$ the physical
system is retained and $t = 0$ removes the weak overlaps. Both matrices are computed in this way at seven values of $t$ evenly
spaced in $[-1, 1]$. Since there are only four active electrons, every matrix element is a polynomial in $t$ of at most fourth degree,
so the polynomial through the seven points is exact rather than a fit, and its fifth- and
sixth-order coefficients vanish. The coefficient of $t^m$ is the contribution of weak order $m$, counted as in XR, where
the biorthogonal integrals of $t = 1$ are fixed and only the explicit overlap factors are expanded. Summing the
coefficients up to $t^n$ and diagonalizing therefore yields the same truncated expansion as \bxr{K}{n}, for every $K$
and $n$, independently of the implementation, and the sum up to $t^4$ gives $E_P$.

The matrices of the implementation agree element-wise with this reference to $10^{-13}$ in the overlap,
$10^{-9}$--$10^{-10}$ in the Hamiltonian for weak orders 0 and 1 and $\sim10^{-7}$ at weak order 2. The larger deviation at second order originates from the core--core overlap that XR keeps and the reference orthogonalizes. The energies agree to within
0.01\muEh\ for $K = 1, 2, 3$, with complete and selected fragment spaces.

As can be seen from Table~\ref{tab:oracle}, the energies converge in $K$ and $n$, with XR[1] often worse than XR[0], because at zeroth order the overlap corrections come only from the biorthogonalized integrals, which are much more robust with respect to the overlap than the series expansion of Eq.~\eqref{eq:Spractical}, leading to larger inaccuracies for higher orders than XR[0] for small or even negative eigenvalues of the truncated overlap.
For the case of Be$_2$ with frozen 1s already a single exact pair removes the breakdown caused by the indefinite truncated overlap and keeps the lowest eigenvalue within $10^{-3}$ of the exact reference.
The energy is within
26\muEh\ of $E_P$ already at $n = 0$ for $K \geq 1$ versus $-2243$ to $-6206\muEh$ for $K = 0$ and, for $K = 1$, within
0--4\muEh\ at $n = 2$, in both basis sets and at both distances. More strong pairs help less than the step
$K = 0 \to 1$, but instead the weak orders become the more important series to converge at that point.

\begin{table}
    \caption{\label{tab:oracle}
    $E - E_P$ in $\mu E_\mathrm{h}$ for $K$ exact pairs at weak order
    $n$ for Be$_2$ with frozen cores (b: $\mathbf{S}$ indefinite, spurious lowest root).}
    \begin{ruledtabular}
    \begin{tabular}{llrrrr}
        & $n$ & $K = 0$ & $K = 1$ & $K = 3$ & $K = 4$ \\
        \hline
        6-31G, 3.0\,\AA   & 0 & $-2243$ & $-7.7$  & $-11.7$ & $-0.1$ \\
                          & 1 & b                & $+7.5$  & $-3.5$  & $0.0$ \\
                          & 2 & b                & $-0.2$  & $+0.3$  & $0.0$ \\
        6-31G, 2.6\,\AA   & 0 & $-6206$ & $+25.9$ & $+18.6$ & $+4.9$ \\
                          & 1 & b                & $+45.5$ & $-20.0$ & $+0.1$ \\
                          & 2 & $+840$  & $0.0$   & $+1.9$  & $0.0$ \\
        cc-pVDZ, 3.0\,\AA & 0 & $-4671$ & $+25.7$ & $+16.8$ & $+7.8$ \\
                          & 1 & b                & $+51.9$ & $+0.8$  & $+2.8$ \\
                          & 2 & $+907$  & $+4.2$  & $+6.9$  & $0.0$ \\
    \end{tabular}
    \end{ruledtabular}
\end{table}

\subsection{\label{sec:res_be2}Convergence along the beryllium dimer binding curve}

\begin{figure}
    \includegraphics[width=\columnwidth]{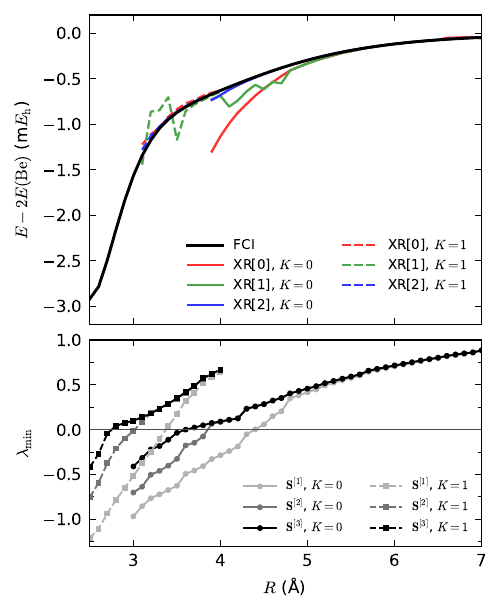}
    \caption{\label{fig:be2}Be$_2$, cc-pVTZ, frozen 1s. Top: bond potential $E - 2E(\mathrm{Be})$ of FCI and of XR[0],
    XR[1] and XR[2] for $K = 0$ (solid) and $K = 1$ (dashed), shown where $\lambda_\mathrm{min}(\mathbf{S}^{[2]}) > 0$.
    Bottom: lowest eigenvalue of the truncated overlap $\mathbf{S}^{[n]}$, $n = 1, 2, 3$, of the product states ($K = 0$)
    and of the weak series relative to $\mathbf{S}^{(0)}$ ($K = 1$).}
\end{figure}

Figure~\ref{fig:be2} follows the series along the Be$_2$ binding curve in cc-pVTZ (frozen 1s, 29 active orbitals per atom,
neutral singlets and triplets, cation doublets as well as anion doublets and quartets with at most 20 states per sector, every
point optimized on its own) against the frozen-core FCI. Energies are shown only where the truncated overlap
$\mathbf{S}^{[2]}$ is positive definite, i.e.\ from 3.9\,\AA\, for $K = 0$ and from 3.1\,\AA\, for $K = 1$, whereas
the lower panel shows $\lambda_\mathrm{min}$ at all computed points. At $K = 0$, $\mathbf{S}^{[1]}$ stays indefinite up
to 4.3\,\AA. XR[0] is too low by 0.5--0.6\mEh\ where the curves start and XR[1] oscillates, while
XR[2] is within 65\muEh\ of FCI from 3.9\,\AA\ and within 10\muEh\ from 4.3\,\AA\ (Fig.~\ref{fig:be2}, top). The bridge with one strong
pair makes $\mathbf{S}^{[2]}$ positive definite 0.8\,\AA\, earlier, and its series converges at second order from
3.2\,\AA\ ($\lambda_\mathrm{min}$ of $\mathbf{S}^{[2]}$ and $\mathbf{S}^{[3]}$ agree, Fig.~\ref{fig:be2}, bottom). \bxr{1}{0} is smooth and above FCI
at every point, and \bxr{1}{2} is within 25\muEh\ from 3.3\,\AA. At 3.1\,\AA\ an intruder state has been
removed from \bxr{1}{2}.
XR[1] oscillates also at $K = 1$, as already discussed in Sec.~\ref{sec:res_oracle}. Toward the minimum near 2.45\,\AA\ the weak series is not converged with one strong pair, since
several singular values of the orbital overlap approach one at that point, and a larger $K$ is needed, as in Table~\ref{tab:oracle}.
Be$_2$ also shows that the thresholds of Sec.~\ref{sec:res_rule} are conservative, since $K = 0$ XR[2] is within
65\muEh\ already at $\lambda_\mathrm{min}(\mathbf{S}^{[2]}) = $ 0.07--0.09.

\subsection{\label{sec:res_rule}When the bridge is needed}

The applications below show that a converged series is not always sufficient. Across the borylene path of
Sec.~\ref{sec:res_borylene}, $K = 0$ XR[1] and XR[2] fall below FCI by up to 0.76\mEh\ at points whose series is
converged to 0.4\,\% between $n = 2$ and 3, and the size of the singlet deviations is ordered by $\lambda_\mathrm{min}$
itself, within 12\muEh\ for $\lambda_\mathrm{min} \gtrsim 0.64$, about $-8\muEh$ at 0.43, and
$-47$ to $-160\muEh$ at 0.28--0.37, where the series may also oscillate (singlet of 7 T b, $\lambda_\mathrm{min}
= $ 0.30: XR[1] $+103$, XR[2] $-48\muEh$). Neither larger fragment state spaces nor further charge sectors change
these deviations, whereas $K = 1$ removes them at every point. The working rule is thus $K = 1$ for
$\lambda_\mathrm{min}(\mathbf{S}^{[2]}) \lesssim 0.5$ if $\mu E_\mathrm{h}$ accuracy is required, and already for
$\lambda_\mathrm{min} \lesssim 0.25$ for m$E_\mathrm{h}$ accuracy. The rule is based on a few empirical data points and therefore chosen to be very conservative, since e.g.\ the
copper--nitroxide unit of Sec.~\ref{sec:res_cu} has $\lambda_\mathrm{min} = $ 0.32--0.33 and is accurate to
7\muEh\ at $K = 0$ XR[2], although its XR[0] and XR[1] are off by up to 1.4\mEh. With $K = 1$ the weak series is converged at weak order
0 for the borylene path and the photosensitizer, which makes \bxr{1}{0} the production method there, while for the
copper--nitroxide unit weak order 0 yields very accurate exchange couplings, but absolute energies that are further off
(Sec.~\ref{sec:res_cu}).

\subsection{\label{sec:res_cu}Exchange coupling in a copper(II)--nitroxide breathing crystal}

The Cu(hfac)$_2$--nitronyl nitroxide unit of the companion paper\cite{PaperA} (Fig.~\ref{fig:structures}) is cut from the crystal structures of the
breathing crystal at 30 and 298\,K,\cite{Romanenko.2011} which provide the equatorial (Cu--O 2.089\,\AA) and the axial
(2.343\,\AA) coordination of the nitroxide. Its active space, 30 electrons in 20 orbitals (cc-pVDZ), contains the Cu
4p$_\sigma$ orbital that points at the coordinating O and the N--O $\sigma$ pair of the nitroxide. The reference is a DMRG calculation ($M = 1000$, discarded weight $\sim10^{-11}$)
in the same orbitals.\cite{PaperA} The 4p$_\sigma$ orbital and the O lone pairs form a strong pair, which makes
the first-order overlap indefinite in the equatorial ($\lambda_\mathrm{min}(\mathbf{S}^{[1]}) = $ $-0.01$) and
nearly so in the axial unit (0.09). At $K = 0$, XR[0] and XR[1] are therefore 0.6--1.4\mEh\ too low and
give an exchange coupling that is off by 5--14\,cm$^{-1}$, while the series converges at XR[2]
(Table~\ref{tab:cu}). With the strong pair exact, \bxr{1}{0} lowers the absolute errors seven- to eightfold, to
$-78$ to $-119\muEh$. These remaining errors are those of the weak series at order 0 and are nearly
the same for both spins, so that \bxr{1}{0} reproduces $J = $ $-11.55$ and $+14.13$\,cm$^{-1}$ to
0.3 and 0.65\,cm$^{-1}$, including the switch from antiferromagnetic to ferromagnetic coupling. The
bridge thus recovers the exchange coupling at the lowest order, where the plain series needs second order.

\begin{table}
    \caption{\label{tab:cu}XR $-$ DMRG, $M=1000$, in
    $\mu E_\mathrm{h}$ and $J$ in cm$^{-1}$ for Cu(hfac)$_2$--nitronyl nitroxide (30, 20), cc-pVDZ, density filter $10^{-10}$.}
    \begin{ruledtabular}
    \begin{tabular}{llrrr}
        & & S & T & $J$ \\
        \hline
        eq. & XR[0]      & $-958$  & $-1007$ & $-6.20$ \\
            & XR[1]      & $-1312$ & $-1350$ & $-7.32$ \\
            & XR[2]      & $-6.9$  & $-7.1$  & $-11.52$ \\
            & \bxr{1}{0} & $-116$  & $-119$  & $-11.24$ \\
            & DMRG       &                  &                  & $-11.55$ \\
        ax. & XR[0]      & $-590$  & $-699$  & $+26.04$ \\
            & XR[1]      & $-646$  & $-776$  & $+28.46$ \\
            & XR[2]      & $+2.8$  & $+4.4$  & $+13.95$ \\
            & \bxr{1}{0} & $-78$   & $-84$   & $+14.78$ \\
            & DMRG       &                  &                  & $+14.13$ \\
    \end{tabular}
    \end{ruledtabular}
\end{table}

\subsection{\label{sec:res_borylene}Dinitrogen reduction at a borylene}

\begin{figure}
    \includegraphics[width=\columnwidth]{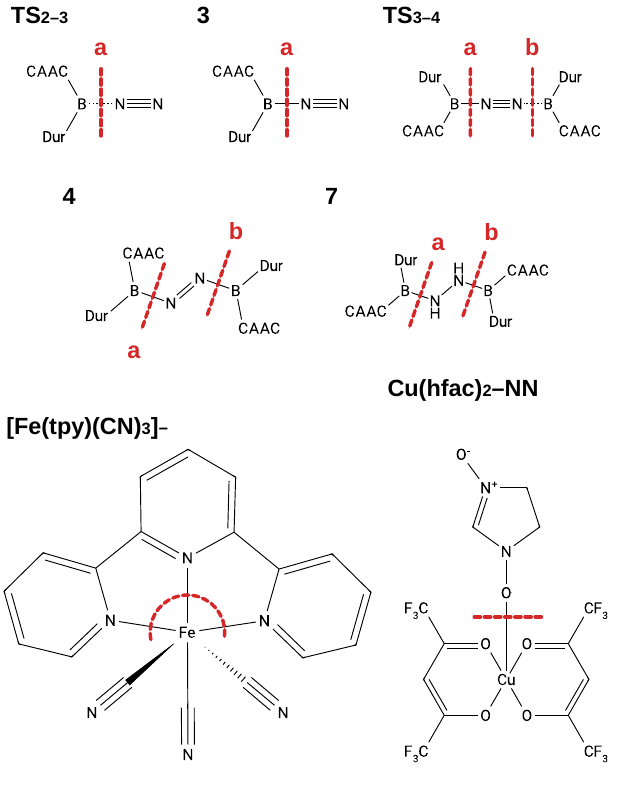}
    \caption{\label{fig:structures}Structures and fragment cuts (red). Top and middle: points of the borylene N$_2$
    path of Ref.~\onlinecite{Yu.2026} (CAAC = cyclic (alkyl)(amino)carbene with an N-Dipp group, Dur = duryl). Cut a
    separates a borylene from the N$_2$ unit, cut b the B--N$_2$ unit from the second borylene. Bottom:
    [Fe(tpy)(CN)$_3$]$^-$, cut into Fe(CN)$_3^-$ and terpyridine, and the Cu(hfac)$_2$--nitronyl nitroxide (NN) unit of
    the breathing crystal, cut at the Cu--O(NO) bond (one pair, NN truncated to the 4,5-dihydro ring, the two crystal
    structures have the same bonding and differ in the Cu--O distance).}
\end{figure}

Dinitrogen fixation and reduction by a bis(borylene), (CAAC)DurB, was the first example of N$_2$ activation at a
p-block element.\cite{Legare.2018} Along the reaction path computed by Yu and Hall,\cite{Yu.2026} which consists of DFT-optimized
intermediates and transition states with the full CAAC and duryl substituents, every elementary step forms or breaks a
single B--N bond, which makes the path a natural test for a bridge with one strong pair. Each point is cut twice, with
step a cutting into a borylene and the N$_2$ unit and step b into the B--N$_2$ unit and the second borylene
(Fig.~\ref{fig:structures}). The borylene carries
the $\pi$ orbitals normal to the (B, C$_\mathrm{carbene}$, N$_\mathrm{ring}$) plane on these three atoms plus the in-plane
acceptor on B (2 + 2 orbitals), N$_2$ its $\pi$ system (3 + 3) and B--N$_2$ both (5 + 5), with AVAS-type fragment orbitals
from fragment SCF calculations (ano-rcc-vdzp, RI), and FCI references in the joint active spaces of 10 or 14 orbitals.

The fragment-state decomposition showed early on that the charge sectors matter more than the number of states, because the
triplet of the truncated intermediate 4, at first 2.6\mEh\ above FCI at $K = 0$ and $K = 1$ alike, is
72\,\% B$^+$N$_2^-$ charge transfer, i.e.\ dominated by ion sectors that had only their lowest multiplicities.
With the charges $0, \pm1, \pm2$ and all multiplicities allowed by the active space, the same point is within
1.0\muEh\ at $K = 1$. These enlarged sectors, however, lower $\lambda_\mathrm{min}$ by about 0.04 and
slow down the series, and at $K = 0$ the higher orders fall below FCI as described in Sec.~\ref{sec:res_rule}.
Table~\ref{tab:borylene} collects the energies of both spin states along the path with the same sectors. With $K = 1$ the points with complete fragment spaces (step a) are within 3\muEh\ of FCI,
and those with HCI fragment spaces (step b, $\varepsilon = 10^{-5}$) within 11--60\muEh, which is the level of
the selection error measured independently at $K = 0$ (16--20\muEh\ for the triplet of 4 b). The transition
states TS$_{2\text{--}3}$ and TS$_{3\text{--}4}$, whose $\lambda_\mathrm{min}$ is above 0.6, are within 2--20\muEh\ already at $K = 0$.

\begin{table}
    \caption{\label{tab:borylene}XR $-$ FCI in $\mu E_\mathrm{h}$ at XR[2] ($K = 0$)
    and \bxr{1}{2} for the singlet (S) and the triplet (T) for the borylene N$_2$ path,\cite{Yu.2026} with $\lambda_\mathrm{min}(\mathbf{S}^{[2]})$ of the singlet. Step
    a uses FCI per fragment and step b HCI with $\varepsilon = 10^{-5}$ per fragment. 4\_trun is the truncated model of 4,
    and 7 S and 7 T denote intermediate 7 at its singlet and triplet geometry.}
    \begin{ruledtabular}
    \begin{tabular}{lrrrrr}
        point & $\lambda_\mathrm{min}$ & S, $K=0$ & S, $K=1$ & T, $K=0$ & T, $K=1$ \\
        \hline
        TS$_{2\text{--}3}$ a  & 0.64 & $+2.0$    & --               & $+1.2$    & -- \\
        3 a       & 0.43 & $-8.5$    & $+2.0$  & $-74.5$   & $+2.1$ \\
        TS$_{3\text{--}4}$ a  & 0.43 & $-8.3$    & $+2.2$  & $-72.7$   & $+2.2$ \\
        4 a       & 0.34 & $-73.7$   & $+2.0$  & $-313.7$  & $+2.3$ \\
        4\_trun a & 0.37 & $-50.7$   & $+0.7$  & $-207$    & $+1.0$ \\
        7 T a     & 0.28 & $-160.0$  & $+1.7$  & $-758.2$  & $+2.2$ \\
        7 S a     & 0.30 & $-113.1$  & $+1.7$  & $-576.4$  & $+2.5$ \\
        TS$_{3\text{--}4}$ b  & 0.68 & $+11.5$   & --               & $+19.5$   & -- \\
        4 b       & 0.37 & $-47.8$   & $+25.5$ & $-98.1$   & $+59.4$ \\
        4\_trun b & 0.32 & $-101.7$  & $+41.0$ & $-282.6$  & $+54.5$ \\
        7 T b     & 0.30 & $-48.1$   & $+10.6$ & $-519.4$  & $+16.4$ \\
        7 S b     & 0.32 & $-46.7$   & $+12.9$ & $-347.7$  & $+21.1$ \\
    \end{tabular}
    \end{ruledtabular}
\end{table}

\subsection{\label{sec:res_photo}A transition-metal photosensitizer}

Fe(II) photosensitizers with polypyridine and cyanide or carbene ligands are earth-abundant alternatives to Ru(II)
dyes,\cite{Wenger.2018, Chabera.2017} whose photophysics is decided by the ordering of metal-centered (MC) and
metal-to-ligand charge-transfer (MLCT) states. For [Fe(tpy)(CN)$_3$]$^-$, with the geometry of its crystal structure,\cite{Vittardi.2021} cut into
Fe(CN)$_3^-$ and the terpyridine (tpy) (Fig.~\ref{fig:structures}), the overlap screen with fragment orbitals from closed-shell fragment SCF
calculations gives $\lambda_\mathrm{min} = $ 0.86, and plain XR reproduces FCI to 2\muEh. The physics of
this active space, however, is wrong, because the quintet is the lowest state, and the lowest triplet is metal-centered instead of $^3$MLCT. The fragment cut runs through the dative Fe--N(tpy) bonds, and ground-state fragment orbitals carry neither the
antibonding tpy-$\sigma$ part of the e$_g$ orbitals nor the tpy lone pairs, so that the ligand field of tpy is missing. A
state-averaged CASSCF(12,12) of the complex with SC-NEVPT2 restores the correct ordering, a low-spin singlet ground
state, $^3$MLCT as the lowest triplets at 1.05--1.21\,eV and the quintet at 2.1\,eV.

\begin{figure}
    \includegraphics[width=\columnwidth]{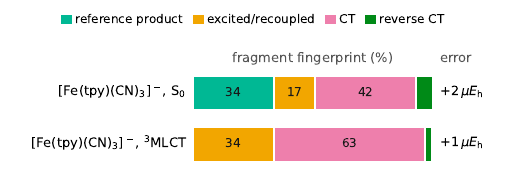}
    \caption{\label{fig:fingerprints}Fragment fingerprints of [Fe(tpy)(CN)$_3$]$^-$ for (11$|$3) and $K = 1$ with weights of the
    fragment-state products in the XR[2] singlet ground state and $^3$MLCT state, grouped into the reference product
    (Fe(CN)$_3^-$ and tpy, both in their ground states), excited or spin-recoupled fragments in these charges, charge
    transfer Fe $\to$ tpy and reverse charge transfer, the $\sigma$ donation tpy $\to$ Fe, with the error of each state
    against FCI in the same orbitals.}
\end{figure}

To keep this physics in a fragment basis, the relaxed active orbitals are made strictly fragment-local, i.e.\ each
orbital is expanded only in the atomic orbitals of its own fragment, the inactive space by projection onto the atomic
orbital span of each fragment and the active space by a split of the atomic-orbital coefficients orthogonal to the
fragment cores. Strict locality has a price, since the delocalized dative bonds across the cut cannot be represented
(Table~\ref{tab:photo}). With 10 Fe and 2 tpy orbitals active, (10$|$2), the localized CASCI is 475\mEh\ above
the relaxed one, although the gaps keep 75--80\,\% of their relaxed values. Moving the two inactive directions
that the local cores represent worst, the $\sigma$ donation of the Fe--N(tpy) bonds, into the active space, (11$|$3),
recovers 417 of these 475\mEh, and the localized singlet--triplet and singlet--quintet gaps
(33.7 and 73.7\mEh) agree with the relaxed ones (30.3 and 73.7\mEh). The dative bonds
are now active and appear as charge transfer between the fragments. With $K = 1$ (see below) the XR[2] singlet is
50\,\% Fe(CN)$_3^-$$\times$tpy (of it 34\,\% both fragments in singlets and 17\,\% a
triplet pair), 42\,\% Fe(CN)$_3$$\times$tpy$^{\bullet-}$ and 7\,\% Fe(CN)$_3^{2-}$$\times$tpy$^{\bullet+}$,
the $\sigma$ donation of the dative bonds, while the triplet is 63\,\% Fe(III)$\times$tpy$^{\bullet-}$, i.e.\
$^3$MLCT, 34\,\% Fe(CN)$_3^-$$\times$tpy, mostly a local tpy $\pi\pi^*$ triplet, and 3\,\%
$\sigma$ donation (Fig.~\ref{fig:fingerprints}).

The price of this locality is a much stronger coupling, $\lambda_\mathrm{min} = $ 0.60 for (10$|$2) and
0.39 for (11$|$3), in the range where the rule of Sec.~\ref{sec:res_rule} asks for the bridge. At $K = 0$,
XR[0] is within 1--15\muEh, but the higher orders drift by up to $+108$ and $+295\muEh$
without converging. With $K = 1$, XR[0], XR[1] and XR[2] agree with FCI to 1.4\muEh\ for (10$|$2) and to
4.9, 2.8 and 2.3\muEh\ for (11$|$3), monotonic and converged at weak order 0.
The triplet shows a similar trend with
$+1.2$, $+1.5$ and $+1.4\muEh$ at $K = 1$, against $+0.7$, $-70$ and $+130\muEh$
at $K = 0$. The localized singlet--triplet gap of 33.65\mEh\ (0.92\,eV) is thus reproduced to
3.8, 1.4 and 0.9\muEh\ (at most 0.8\,cm$^{-1}$), against errors of up to
165\muEh\ at $K = 0$.
The quintet has
$\lambda_\mathrm{min} = $ 0.46 and is accurate to $+25\muEh$ already at $K = 0$ XR[2].

\begin{table}
    \caption{\label{tab:photo}Localized CASCI energy of the singlet relative to the relaxed
    SA-CASSCF (m$E_\mathrm{h}$) for [Fe(tpy)(CN)$_3$]$^-$, $\lambda_\mathrm{min}(\mathbf{S}^{[2]})$ of the singlet, and XR $-$ FCI of the singlet in
    $\mu E_\mathrm{h}$ at XR[0]/XR[1]/XR[2] for $K = 0$ and $K = 1$ and T: triplet of (11$|$3).
}
    \begin{ruledtabular}
    \begin{tabular}{lrrll}
        split & $\Delta E_\mathrm{loc}$ & $\lambda_\mathrm{min}$ & $K = 0$ & $K = 1$ \\
        \hline
        (10$|$2) & $+475$ & 0.60 & $+1.4/-23.5/+108$ & $+1.4/+1.4/+1.4$ \\
        (11$|$3) & $+58.5$ & 0.39 & $+15/-100/+295$ & $+4.9/+2.8/+2.3$ \\
        T & & & $+0.7/-70/+130$ & $+1.2/+1.5/+1.4$ \\
    \end{tabular}
    \end{ruledtabular}
\end{table}

This trade-off between the cost of strict locality and the strength of the coupling is general for covalently bound
fragments. Fragment-local orbitals keep the fragment states transferable and interpretable, but they move the
bonds into the inter-fragment coupling. The bridge is what makes this coupling tractable, since it treats the one or two
bond pairs at the cut exactly and leaves the rest to the converging series.

\section{\label{sec:conclusion}Conclusions and Outlook}

The overlap series of excitonic renormalization converges or fails depending only on the singular values of the
inter-fragment orbital overlap. In the corresponding-orbital basis the overlap operator factorizes exactly into one factor
per orbital pair, each a finite polynomial in the overlap of its pair, so that the few strongly overlapping pairs can be
summed to all orders on a small bridge Fock space, while the remaining pairs keep the converging XR series. The fragment
states are split exactly by the occupation of their strong orbitals, and the matrix elements factorize into bridge tables
and transition densities of the weak parts, so that the fragment states are still those of the isolated fragments.

The applications show that one exact pair is enough for the contacts that dominate chemistry: a metal--ligand bond, a
covalent bond formed and broken along a reaction path, and the dative bonds of a photosensitizer cut into its metal and ligand
fragments. For the borylene path and the photosensitizer, the bridge with $K = 1$ agrees with FCI to a few
$\mu E_\mathrm{h}$ wherever the fragment spaces are complete, and its weak series is converged at weak order 0. The size
of the lowest eigenvalue of the product-state overlap, and not only its convergence with the order, decides when the
bridge is needed. For the copper--nitroxide unit, whose first-order overlap is indefinite, the bridge at weak order zero
reproduces the exchange coupling to 0.7\,cm$^{-1}$, where plain XR needs second order.
For the photosensitizer the
bridge reproduces the singlet--triplet gap to 1\muEh\ and turns the strong coupling that strictly fragment-local orbitals
create into a $\mu E_\mathrm{h}$-accurate expansion, so that the localized active space keeps the physics of the relaxed
CASSCF of the complex.

\begin{acknowledgments}
The author thanks Anthony Dutoi for interesting discussions about XR and the in-house code. Special thanks go to Patrick Norman for hosting and supporting the author at KTH and to Andreas Dreuw for his continued support.
Funding by the Deutsche Forschungsgemeinschaft (DFG, German Research Foundation) -- project number 551708160 and access to the compute resources used in this research from the KCSC Center for High Performance Computing, KTH Royal Institute of Technology, Sweden, are acknowledged as well.
Generative AI (Claude Opus 5.5, Anthropic) was used for language editing, LaTeX typesetting and parts of the
implementation, whose correctness was verified against full product-space evaluations and
FCI reference data. All scientific content, ideas and interpretations are the author's own.
\end{acknowledgments}

\section*{Author Declarations}
\subsection*{Conflict of Interest}
The author has no conflicts to disclose.

\section*{Data Availability Statement}
The data that support the findings of this study as well as the in-house code are available from the author upon reasonable request.

\appendix

\section{\label{app:mixed}Representative mixed terms}

For one strong pair $s$, with the bridge strings $\mu\nu$ and $\mu'\nu'$ of bra and ket, their weak parts
$\psi_\mu, \psi_\nu$ and $\psi'_{\mu'}, \psi'_{\nu'}$ on $A$ and $B$, the prefactor
$\epsilon_{\mu\nu}\epsilon_{\mu'\nu'}$ and the sums over the strings implied, the following three terms all derive from
the same one-electron term $h^{q_B}_{s_A}\opr{c}_{q_B\tau}\opr{a}^{s_A\tau}$ with a weak creator $q\in\mathcal{W}$ on
$B$ and a bridge annihilator on $A$:
\begin{enumerate}
    \item \emph{Weak order 0:}
    \begin{multline*}
        -\sum_\tau\sum_{q} h^{q_B}_{s_A}\,(-1)^{n(\mu'\nu')+N(\psi'_{\mu'})}\,
        \sandwich{\mu\nu}{\opr{T}_\mathcal{B}\opr{a}^{s_A\tau}}{\mu'\nu'} \\
        \times\braket{\psi_\mu}{\psi'_{\mu'}}\,\sandwich{\psi_\nu}{\opr{a}^\dagger_{q\tau}}{\psi'_{\nu'}} .
    \end{multline*}
    \item \emph{Weak order 1 through an overlap factor,} $\sigma_j\,{:}\opr{c}_{A_j\tau'}\opr{a}^{B_j\tau'}\,\opr{c}_{q_B\tau}\opr{a}^{s_A\tau}{:}$:
    \begin{multline*}
        \sigma_j h^{q_B}_{s_A}\,(-1)^{n(\mu'\nu')}\,\sandwich{\mu\nu}{\opr{T}_\mathcal{B}\opr{a}^{s_A\tau}}{\mu'\nu'} \\
        \times\sandwich{\psi_\mu}{\opr{a}^\dagger_{j\tau'}}{\psi'_{\mu'}}\,\sandwich{\psi_\nu}{\opr{a}^\dagger_{q\tau}\opr{a}_{j\tau'}}{\psi'_{\nu'}} .
    \end{multline*}
    \item \emph{Weak order 1 through a $\delta$ move,} the weak creator moved from $q_B$ to $q_A$ with the weight $\sigma_q$:
    \begin{multline*}
        -\sigma_q h^{q_B}_{s_A}\,(-1)^{n(\mu'\nu')}\,\sandwich{\mu\nu}{\opr{T}_\mathcal{B}\opr{a}^{s_A\tau}}{\mu'\nu'} \\
        \times\sandwich{\psi_\mu}{\opr{a}^\dagger_{q\tau}}{\psi'_{\mu'}}\,\braket{\psi_\nu}{\psi'_{\nu'}} .
    \end{multline*}
\end{enumerate}
The signs follow from Eq.~\eqref{eq:factorized}.

\bibliography{paper_B}

\end{document}